\documentclass[twocolumn]{aastex702}
\usepackage{graphicx}
\usepackage{amsmath}
\usepackage{color, hyperref, epsfig}
\usepackage{apjfonts, natbib}
\usepackage{appendix}
\usepackage{float}
\usepackage{bm} 
\usepackage{comment}

\shorttitle{HST Astrometry of Two Nearby TDEs}
\shortauthors{Li et al.}

\begin{document}

\title{Localizing Two Nearby Tidal Disruption Events to within a Few Parsecs of Their Host Photometric Centers with the Hubble Space Telescope}

\author[orcid=0009-0009-4837-2165]{Shuaiyi~Li}
\affiliation{Department of Astronomy, University of Science and Technology of China, Hefei, 230026, China}
\affiliation{School of Astronomy and Space Sciences,
University of Science and Technology of China, Hefei, 230026, China}
\affiliation{Department of Astronomy, Tsinghua University, Beijing 100084, China}
\email{lishuaiy25@mails.tsinghua.edu.cn}

\author[orcid=0000-0003-3824-9496]{Jiazheng~Zhu}
\affiliation{Department of Astronomy, University of Science and Technology of China, Hefei, 230026, China}
\affiliation{School of Astronomy and Space Sciences, University of Science and Technology of China, Hefei, 230026, China}
\email{jiazheng@mail.ustc.edu.cn}

\author[orcid=0000-0002-7152-3621]{Ning~Jiang}
\affiliation{Department of Astronomy, University of Science and Technology of China, Hefei, 230026, China}
\affiliation{School of Astronomy and Space Sciences, University of Science and Technology of China, Hefei, 230026, China}
\email[show]{jnac@ustc.edu.cn}
\correspondingauthor{Ning~Jiang}

\author[orcid=0000-0002-9634-2923]{Zhen-ya~Zheng}
\affiliation{Shanghai Astronomical Observatory, Chinese Academy of Sciences, 80 Nandan Road, Shanghai 200030, People's Republic of China}
\email[show]{zhengzy@shao.ac.cn}
\correspondingauthor{Zhen-Ya~Zheng}

\author[orcid=0000-0002-2528-0761]{Shuairu~Zhu}
\affiliation{Shanghai Astronomical Observatory, Chinese Academy of Sciences, 80 Nandan Road, Shanghai 200030, People's Republic of China}
\affiliation{School of Astronomy and Space Sciences, University of Chinese Academy of Sciences, No. 19A Yuquan Road, Beijing 100049, People's
Republic of China}
\email{shuairuz@shao.ac.cn}

\begin{abstract}

Recent discoveries of off-nuclear tidal disruption events (TDEs) raise the question of how closely flares that appear nuclear in ground-based images coincide with their host galaxy centers. We use two epochs of archival \textit{Hubble Space Telescope} (\textit{HST}) F606W imaging for each of two nearby TDEs, ASASSN-14ae ($z=0.0436$) and ASASSN-15oi ($z=0.0484$), to test this coincidence on parsec scales. We estimate each flare position from the early-epoch point source in a joint fit to both epochs and from the centroid of the fading emission in the difference image. The two positions differ by 0.75~mas for ASASSN-14ae and 0.98~mas for ASASSN-15oi. Relative to host centers measured from the stellar isophotes with the nuclei masked, the joint fit and difference image yield projected offsets of $5.90\pm1.10$ and $6.11\pm1.12$~pc for ASASSN-14ae, and $4.08\pm0.83$ and $3.29\pm0.84$~pc for ASASSN-15oi, respectively. Adopting the fitted inner S\'ersic centers reduces the offset to about 2--3~pc for ASASSN-14ae and increases it to about 8~pc for ASASSN-15oi. The inferred offsets thus depend more on the choice of stellar center than on the method used to locate the flare, and whether either flare is displaced from its host's dynamical center remains uncertain. This \textit{HST} pilot study illustrates how high-resolution imaging can test a nuclear classification on parsec scales. Wide-field multiband imaging from \textit{Euclid}, the \textit{Nancy Grace Roman Space Telescope}, and the \textit{Chinese Space Station Survey Telescope} will extend this approach to systematically identify off-nuclear TDEs in larger samples.
\end{abstract}


\section{Introduction}

A tidal disruption event (TDE) occurs when tidal forces from a massive black hole tear a star apart. Accretion of some of the debris can produce a flare that reveals an otherwise dormant black hole~\citep{Rees1988,Phinney1989,Evans1989}. Although TDEs have been detected across the electromagnetic spectrum~\citep{Gezari2021}, most are now discovered by wide-field optical surveys. Pan-STARRS~\citep{Gezari2012}, the Palomar Transient Factory (PTF)~\citep{Arcavi2014}, and ASAS-SN~\citep{Holoien2016} yielded early discoveries of individual optical TDEs. The Zwicky Transient Facility (ZTF) subsequently assembled samples large enough for statistical studies of the TDE population~\citep{vV2021,Yao2023}, and the Wide Field Survey Telescope (WFST) is extending these samples to fainter events~\citep{Zhu2026,Wu2026}. Because massive black holes commonly reside in galactic nuclei, optical searches have traditionally prioritized nuclear flares~\citep{Gezari2021,Yao2023}. Off-nuclear TDEs may therefore be underrepresented in these samples.

X-ray observations provided some of the earliest evidence for off-nuclear TDEs. The X-ray transient 3XMM~J215022.4$-$055108 was identified as a candidate TDE powered by an intermediate-mass black hole (IMBH) in a compact stellar system on the outskirts of a larger galaxy~\citep{Lin2020}. More recently, \textit{Einstein Probe} detected EP240222a in real time in X-rays. This event, which also had a faint optical counterpart, provided a secure example of a TDE powered by an IMBH in a galactic halo~\citep{Jin2025}. Optical surveys have since identified off-nuclear TDEs in their own samples, including AT2024tvd, AT2025abcr, and AT2023mfm~\citep{Yao2025,Stein2026,Li2026,Sfaradi2026}. These discoveries raise a related question for the much larger sample of apparently nuclear events. How closely do TDEs that appear nuclear in ground-based images coincide with the photometric centers of their hosts?

High-resolution imaging with the \textit{Hubble Space Telescope} (\textit{HST}) can reveal offsets from the host nucleus that are difficult to establish from ground-based images alone. AT2024tvd, for example, was initially reported to lie at the center of its host. Subsequent analysis of the ZTF data indicated an offset, which \textit{HST} imaging directly resolved and measured to be $0.914$~arcsec ($0.81$~kpc in projection)~\citep{Yao2025}. To test how closely apparently nuclear flares coincide with their host centers on much smaller scales, we searched the \textit{HST} archive and identified ASASSN-14ae ($z=0.0436$) and ASASSN-15oi ($z=0.0484$) as the two best-suited targets in our sample. Both appeared nuclear in ground-based images~\citep{Holoien2014,Holoien15oi}, and their proximity places projected offsets of a few parsecs within reach of milliarcsecond astrometry. In each case, the flare faded substantially between two visits in the same filter, allowing us to isolate its variable emission, and the field contains numerous reference sources for precise relative registration. These properties make ASASSN-14ae and ASASSN-15oi particularly well suited to a proof-of-concept study of TDE localization on parsec scales.

On parsec scales, interpreting a projected offset requires an accurate position for the flare and a reliable photometric center for its host. We cross-check the flare position using two measurements, one from a joint fit to both epochs and the other from the centroid of the variable emission in the difference image. Because residual flare light can bias the apparent nuclear light peak, we use the surrounding stellar isophotes to define the host center and test how the inferred offset changes when we instead adopt the center of the fitted inner S\'ersic component.

The paper is organized as follows. Section~\ref{sec:data} describes the observations and analysis, and Section~\ref{sec:results} presents the results. We discuss the residual nuclear light and compare our results with other TDE localizations in Section~\ref{sec:discussion} and summarize our conclusions in Section~\ref{sec:conclusions}. We adopt a flat cosmology with $\Omega_{\rm M}=0.3$, $\Omega_{\Lambda}=0.7$, and $H_0=70~\mathrm{km\,s^{-1}\,Mpc^{-1}}$. All magnitudes are on the AB system.

\section{Data and Analysis}\label{sec:data}

\subsection{Sample Selection and HST Observations}\label{sec:sample}

Our parent sample comprised the 240 TDE candidates in the published Open mulTiwavelength Transient Event Repository (OTTER) catalog \citep[Table~3]{Franz2026}. The discovery dates reported in that table extend through August 2024. We selected the 76 entries with cataloged redshifts of $z\leq0.05$ so that milliarcsecond astrometry could probe projected offsets on parsec scales. At the upper redshift limit, 1~mas corresponds to 0.98~pc in our adopted cosmology. We then searched the Mikulski Archive for Space Telescopes (MAST) for public \textit{HST} imaging. We retained optical images whose footprints contained the transient position and excluded other types of data, such as spectroscopic exposures. The optical image traces the stellar light used to locate the host center and generally provides more field sources with measurable centroids at both epochs than ultraviolet imaging does. These common sources are needed to register the two images accurately and we required two independent visits separated by at least 180~days in the rest frame with at least one visit obtained while the flare was active so that its brightness changed measurably between epochs. We counted all exposures from a single visit as one epoch. Both visits had to use the same camera and filter to limit differences in image sampling and prevent host-galaxy color gradients from producing residuals in the difference image.

After that, four sources met these criteria. We excluded Arp~299-B~AT1, a flare discovered in the infrared and detected in the radio, because heavy obscuration made it optically faint \citep{Mattila2018}. We also excluded ASASSN-14li, whose two F621M visits were separated by 354.2~days. However, the small subarray contained only two potential reference objects including a foreground star with measurable proper motion and a single background galaxy, providing too few sources for an independent check of the relative astrometry.

Our final sample comprised ASASSN-14ae and ASASSN-15oi. The host of ASASSN-14ae, SDSS~J110840.11+340552.2 ($z=0.0436$), is a quiescent Balmer-strong galaxy in which \textit{HST} imaging resolves a disk and a prominent bulge~\citep{French2020}. Early spectra of the flare showed a blue continuum and broad Balmer emission lines, with broad He\,II emission emerging later~\citep{Holoien2014,Brown2016}. ASASSN-15oi, hosted by 2MASX~J20390918$-$3045201 ($z=0.0484$), showed a blue continuum and broad helium emission lines that faded rapidly over the first three months~\citep{Holoien15oi}. Ground-based imaging placed ASASSN-14ae $0.09 \pm 0.14$~arcsec from its host center~\citep{Holoien2014} and ASASSN-15oi $0.09 \pm 0.06$~arcsec from its host center~\citep{Holoien15oi}. At the respective angular scales of 0.86 and 0.95~pc per mas, these measurements have projected offset uncertainties of about 120 and 57~pc, respectively.

Both targets were observed at two epochs through the broad F606W filter with the ultraviolet-visible (UVIS) channel of Wide Field Camera~3 (WFC3) on \textit{HST} (Table~\ref{tab:visits}). The visits to ASASSN-14ae took place on 2014 June~13 and 2015 May~15 under program~13026 (PI: A.~J.~Levan), separated by 336 days. The visits to ASASSN-15oi took place on 2015 October~13 and 2016 August~7 under program~13853 (PI: S.~B.~Cenko), separated by 299 days. Each visit comprised three dithered exposures, with a total exposure time per visit of 950~s for ASASSN-14ae and 1200~s for ASASSN-15oi. Both flares faded between visits (see Figure~\ref{fig:epochs}), allowing us to locate each transient in the difference image. Each field also contains multiple reference sources for relative image registration and stars for constructing an empirical point spread function (PSF) at each epoch.

\subsection{Image Reduction}
\label{sec:epochs}

We retrieved the charge-transfer-efficiency-corrected exposures (\texttt{flc} files) from the MAST using the association identifiers listed in Table~\ref{tab:visits}.\footnote{The observations are also available as a MAST collection at \url{https://doi.org/10.17909/btry-dw38}.} For each target, we combined the three dithered images from each visit into a single F606W image using AstroDrizzle in DrizzlePac~\citep{Drizzle2002,DrizzlePac}. We applied the WFC3/UVIS geometric distortion solution recorded in the exposure headers~\citep{Bellini2011}, estimated the sky background locally, and used the dithered exposures to identify and reject cosmic rays. We drizzled the unmasked pixels onto an output grid with a pixel scale of $0.03962$~arcsec per pixel, using exposure-time weights, a square kernel, and \texttt{pixfrac}$=1$ so that each input pixel retained its full footprint during projection. 
With this weighting, the AstroDrizzle \texttt{WHT} map records the effective exposure time at each output pixel, and the standard combined product contains no separate \texttt{ERR} extension. We therefore constructed a $1\sigma$ map for each visit by propagating the input \texttt{flc} pixel variances, including photon Poisson noise and detector read noise, with the squared normalized drizzle weights. We used these maps for inverse-variance weighting in the following joint fits and to estimate uncertainties in the difference-image fluxes and centroids.

\begin{table*}[!htbp]
\centering
\caption{\textit{HST}/WFC3 F606W observations\label{tab:visits}}
\begin{tabular}{lcccrrr}
\hline\hline
Target & Program & Association & Date (UT) & Exposure (s) & Phase (days) & $z$\\
\hline
ASASSN-14ae & 13026 & \texttt{ic3503010} & 2014 Jun 13 & 950 & 138.8 & 0.0436\\
            & 13026 & \texttt{ic3505010} & 2015 May 15 & 950 & 474.8 & \\
ASASSN-15oi & 13853 & \texttt{icsg02010} & 2015 Oct 13 & 1200 & 60.0 & 0.0484\\
            & 13853 & \texttt{icsg03010} & 2016 Aug 07 & 1200 & 359.2 & \\
\hline
\end{tabular}
\par\smallskip
\begin{minipage}{.85\linewidth}\footnotesize
\textit{Note.} Exposure is the total per visit. Phase is measured at the visit midpoint in observer-frame days since discovery, MJD 56682.5 for ASASSN-14ae and 57248.2 for ASASSN-15oi \citep{Holoien2014,Holoien15oi}.
\end{minipage}
\end{table*}

\begin{figure*}[!tbp]
\centering
\includegraphics[width=.99\linewidth]{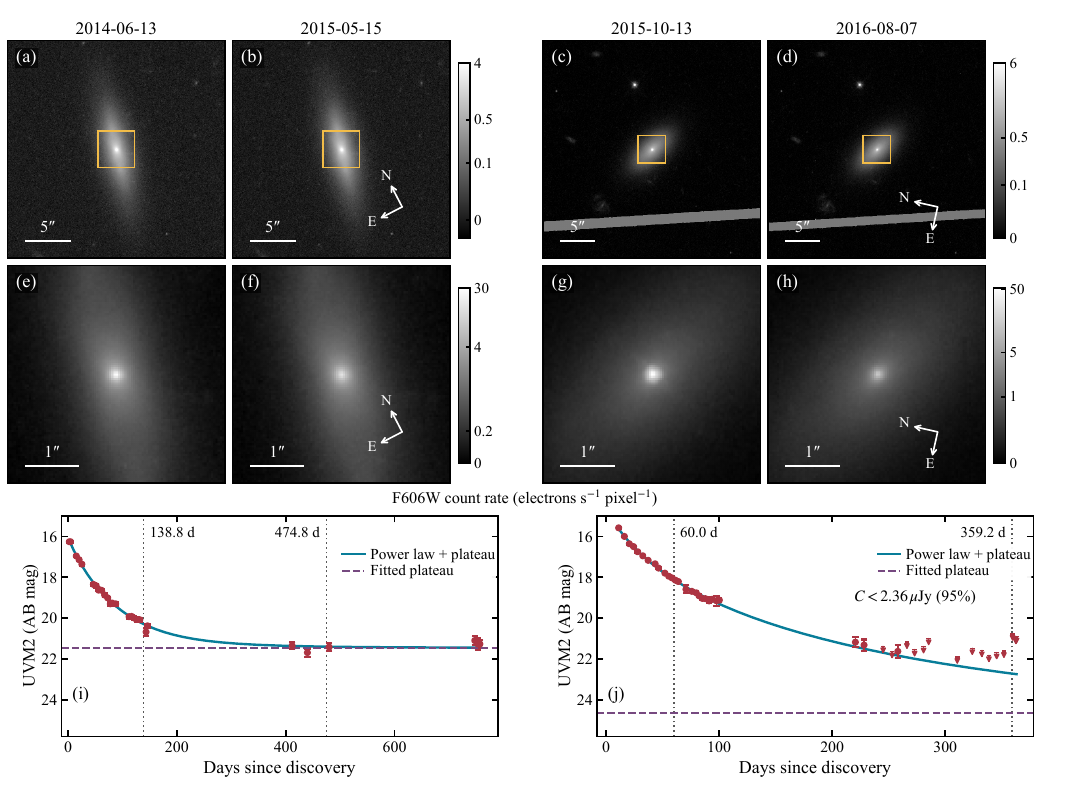}
\caption{F606W images and host-subtracted UVM2 light curves of ASASSN-14ae (left pair of image columns and left light curve) and ASASSN-15oi (right pair and right light curve). Within each pair the earlier visit is on the left. The yellow boxes in (a)--(d) enclose the regions enlarged directly below in (e)--(h). White bars span $5''$ in the full fields and $1''$ in the enlargements. Arrows indicate north and east. Each vertical grayscale gives the count rate in electrons s$^{-1}$ pixel$^{-1}$ for the two adjacent images in its row. The gray strip in the ASASSN-15oi field marks masked pixels. In (i) and (j), red circles and error bars show \textit{Swift}/UVOT detections and their $1\sigma$ uncertainties. The solid curves show the power-law decline plus a constant fitted in flux density. Dotted vertical lines mark the two \textit{HST} visits, labeled in days after discovery. The dashed horizontal line gives the fitted plateau. In (j) downward arrows give $3\sigma$ flux limits for individual visits, and the annotation gives the one-sided 95\% upper bound on the fitted constant $C$.}\label{fig:epochs}
\end{figure*}

Figure~\ref{fig:epochs} places the \textit{HST} visits in the context of the ultraviolet evolution using the host-subtracted \textit{Swift}/UVOT UVM2 photometry from \citet{Hinkle2021}. For each event, we fitted the flux densities with a power-law decline (free index and reference time) plus a nonnegative constant. For ASASSN-14ae, the 28 detections yield a decline index of $-3.52$ and a fitted plateau of $9.45~\mu$Jy. The nearest UVM2 observations measured $20.68\pm0.18$~mag 4.59~days after the first \textit{HST} visit and $21.42\pm0.20$~mag 4.93~days after the second, confirming that the first visit sampled the decline while the second fell on the late-time plateau. For ASASSN-15oi, the 42 epochs include 27 detections and 15 upper limits. Fitting all measured fluxes and uncertainties including signed low-significance measurements gives a decline index of $-3.07$ and a one-sided 95\% upper limit of $2.36~\mu$Jy on the constant component. The nearest UVM2 observations measured $18.14\pm0.05$~mag 1.19~days after the first \textit{HST} visit and a $3\sigma$ limit of $>20.78$~mag 0.25~days after the second, showing that the first visit captured the bright decline whereas the second occurred after the ultraviolet flare had faded below the \textit{Swift}/UVOT detection limit.

\begin{figure*}[!tbp]
\centering
\includegraphics[width=.86\linewidth]{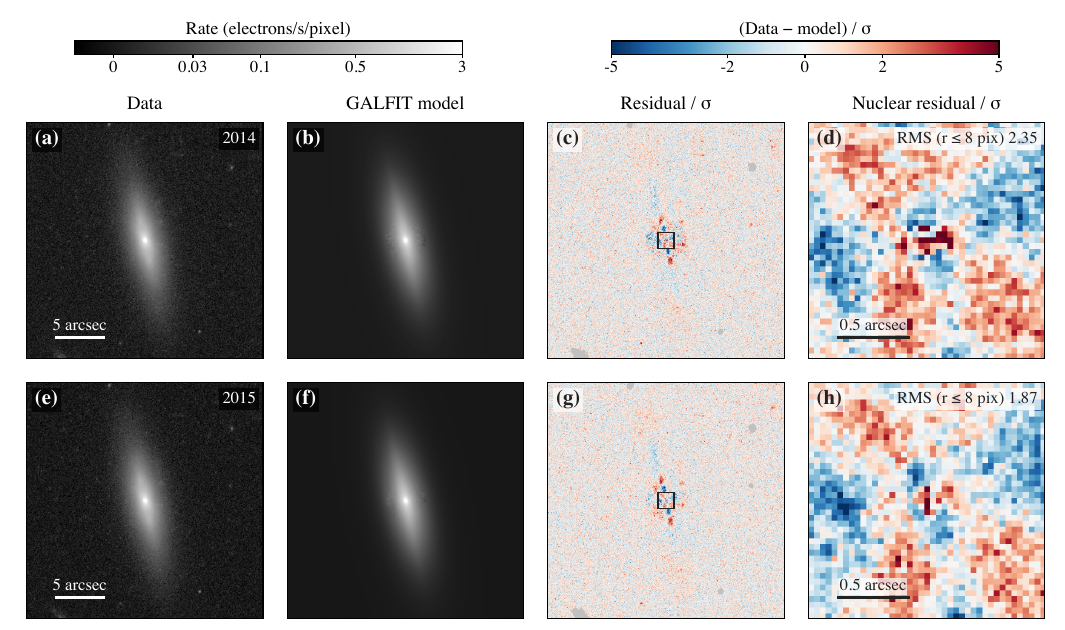}\par\medskip
\includegraphics[width=.86\linewidth]{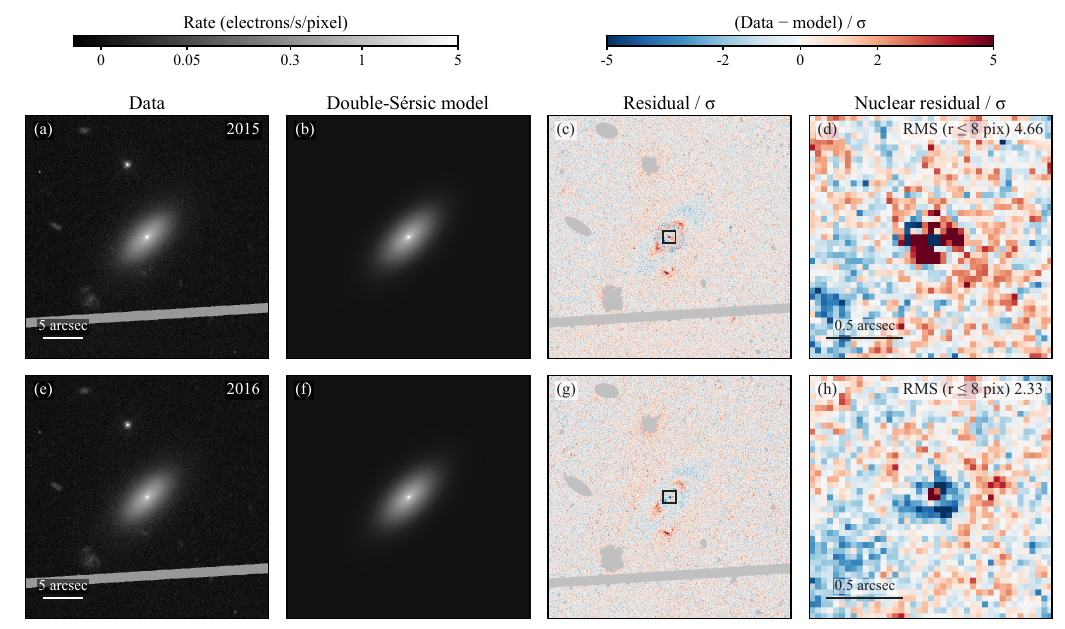}
\caption{Joint F606W fits for ASASSN-14ae (upper two rows, 2014 and 2015) and ASASSN-15oi (lower two rows, 2015 and 2016). In each block the columns give the observed image, the shared host and epoch-specific point source convolved with the PSF, the residual $(\mathrm{data}-\mathrm{model})/\sigma$, and the boxed $41\times41$ pixel region of that residual. The grayscale gives the count rate in electrons s$^{-1}$ pixel$^{-1}$. In the residual maps, red indicates excess light over the model and blue a deficit, in units of the per-pixel uncertainty $\sigma$. Gray marks masked or invalid residual pixels. The bars span $5''$ in the first column and $0.5''$ in the last. The rms in each enlargement is evaluated within an 8-pixel-radius aperture centered on the fitted point-source position in each epoch.}\label{fig:models}
\end{figure*}

\subsection{Relative Registration and Empirical PSFs}\label{sec:reg}

The default \textit{HST} world coordinate system (WCS) of separate visits can differ by several to tens of milliarcseconds, which is comparable to or larger than the parsec-scale offsets we aim to measure. Therefore, we registered the early epoch onto the astrometric frame of the late epoch for each target. We detected field objects with SExtractor \citep{Bertin1996}, requiring at least 20 connected pixels above a $5\sigma$ threshold on the filtered image, and matched their windowed centroids within $0.2$~arcsec. For all candidate reference sources, we required a Gaussian-weighted signal-to-noise ratio (SNR) above 60, no nearby companions, locations away from detector edges, and visual inspection to confirm a well-defined central peak. Among these sources, point-like stars were identified as objects with SExtractor \texttt{CLASS\_STAR} $\geq 0.95$ in at least one epoch. To avoid bias from unmeasured stellar proper motions, we retained only stars with Gaia DR3 proper motion and parallax measurements \citep{Gaia2016,GaiaDR3,Lindegren2021} and propagated their positions between the two visits. In the ASASSN-14ae field, six stars met the criterion, of which only one matched Gaia DR3 with a measured proper motion. Combining this star with 28 extended sources yielded 29 candidate reference objects. In the ASASSN-15oi field, 71 stars met the criterion, of which 20 matched Gaia DR3 and 17 had measured proper motions. Combining these 17 stars with 15 extended sources yielded 32 candidates. Fitting a rigid transformation including two translations and a rotation with outlier rejection retained 25 of 29 sources for ASASSN-14ae and 30 of 32 for ASASSN-15oi, reducing the two-dimensional field rms from 14.55 to 5.07~mas and from 4.10 to 3.15~mas, respectively (Appendix~\ref{app:diagnostics}).

We constructed an empirical PSF for each visit on its native image grid. For each selected star, we estimated the local sky within an annulus of 28--48~pixels ($1.11$--$1.90$~arcsec), excluding bad pixels and masked neighbors, by iteratively clipping pixels outside $\pm3\sigma$ and taking the median. After subtracting this sky value, we measured the stellar centroid, applied a subpixel shift to align all stars to a common center, and scaled each cutout by its flux within a radius of 10~pixels ($0.40$~arcsec). For ASASSN-14ae, we combined the same three high-SNR reference stars in both visits using the pixel-by-pixel median of the unmasked values. For ASASSN-15oi, we screened field stars for neighboring contamination, retaining 45 stars per visit, and at each pixel iteratively clipped values outside $\pm3\sigma$ of the median for up to five iterations before averaging the remaining valid pixels. Finally, we truncated each stacked PSF at a radius of $2.0$~arcsec and normalized its total flux to unity, yielding core full widths at half maximum (FWHMs) of 89 and 95~mas for ASASSN-14ae and 94 and 90~mas for ASASSN-15oi, in chronological order (Appendix~\ref{app:diagnostics}).

\subsection{Decomposition and Image Subtraction}\label{sec:methods}

Near the galaxy center, emission from the unresolved transient is blended with host-galaxy starlight. Since the host structure remains static between the two F606W visits while the nuclear point source fades, we fitted both epochs simultaneously to separate the transient from the underlying galaxy light. In this joint model, each extended host component has its own center, brightness, and structural parameters tied across both epochs, while distinct components within the same galaxy are allowed different centers. To each visit we added an independent point source represented by that visit's empirical PSF, with free position and flux, and a constant sky background. For each trial parameter set, we projected the shared host model onto each visit's drizzled pixel grid via the registered WCS, and used GALFIT \citep{Peng2002,Peng2010} with that visit's empirical PSF to generate the full model image. We summed the squared normalized residuals over all unmasked pixels across both epochs and minimized the total $\chi^2$. For each target, we initialized the fit from multiple starting points, retained the lowest-$\chi^2$ converged solution, and adopted the early-epoch point-source position as our direct estimate of the flare location.

For each galaxy, we tested several host-model parameterizations and retained the one that yielded the lowest $\chi^2$. For ASASSN-14ae, which has a prominent edge-on disk, we used an inner S\'ersic bulge, an edge-on disk, and an outer S\'ersic component, giving 20 shared host parameters and eight epoch-specific parameters in total. For ASASSN-15oi, we modeled the host with two S\'ersic components tracing a compact core and a more extended stellar envelope, giving 14 shared and eight epoch-specific parameters. Figure~\ref{fig:models} shows the resulting decompositions and residuals.

We also used image subtraction to locate the flare without modeling the host-galaxy light. We convolved the image with the smaller PSF FWHM (2014 for ASASSN-14ae and 2016 for ASASSN-15oi) using a matching kernel derived from the empirical PSFs described in Section~\ref{sec:reg}. We then subtracted the late-epoch image from the early-epoch image using HOTPANTS \citep{Alard1998,Becker2015}. The positive nuclear residual traces the light that faded between visits (Figure~\ref{fig:difference}). In each difference image we measured the position of the positive residual with the SExtractor windowed centroid, which iteratively centers a Gaussian weight on the source. We measured the fading flux separately within the elliptical Kron aperture after local background subtraction. We propagated pixel variances through resampling and convolution and used the difference-image noise map to evaluate the formal windowed-centroid error. Since the direct and difference-image positions are measured from the same exposures and use the same astrometric frame, the positional difference between them directly tests the consistency of the two methods.

\section{Results}\label{sec:results}

\subsection{Nuclear Photometry}

The joint fit reproduces the edge-on disk and central concentration of ASASSN-14ae at both epochs (Figure~\ref{fig:models}). The fitted bulge has an effective radius of 173~pc and a S\'ersic index of 1.57. In ASASSN-15oi the two S\'ersic components trace a compact nucleus and a more extended stellar envelope. The inner component has an effective radius of 113~pc and an index of 1.67. Within eight pixels of the point source, the root-mean-square (rms) of the residuals in units of the pixel uncertainty is 2.35 in 2014 and 1.87 in 2015 for ASASSN-14ae. For ASASSN-15oi it is 4.66 in 2015 and 2.33 in 2016. 
These elevated $\sigma$-normalized residuals are confined to the high signal-to-noise core and decrease as the flares fade, consistent with minor empirical-PSF mismatch and unmodeled central structure. Within the same 8-pixel-radius apertures, however, the summed absolute residuals account for only 2.25\% and 1.99\% of the sky-subtracted nuclear flux in the early and late images of ASASSN-14ae, respectively, and 3.78\% and 2.62\% in ASASSN-15oi. As a check on the joint fits, we measured the fading flux and its centroid in the difference images. The two methods give fading fluxes that agree to within about 3\% in both hosts (Table~\ref{tab:flux}) and flare positions that agree to within 1~mas (Section~\ref{error}). Therefore, these small fractional residuals do not significantly bias the inferred fading fluxes or flare positions.

\begin{figure}[!tbp]
\includegraphics[width=\linewidth]{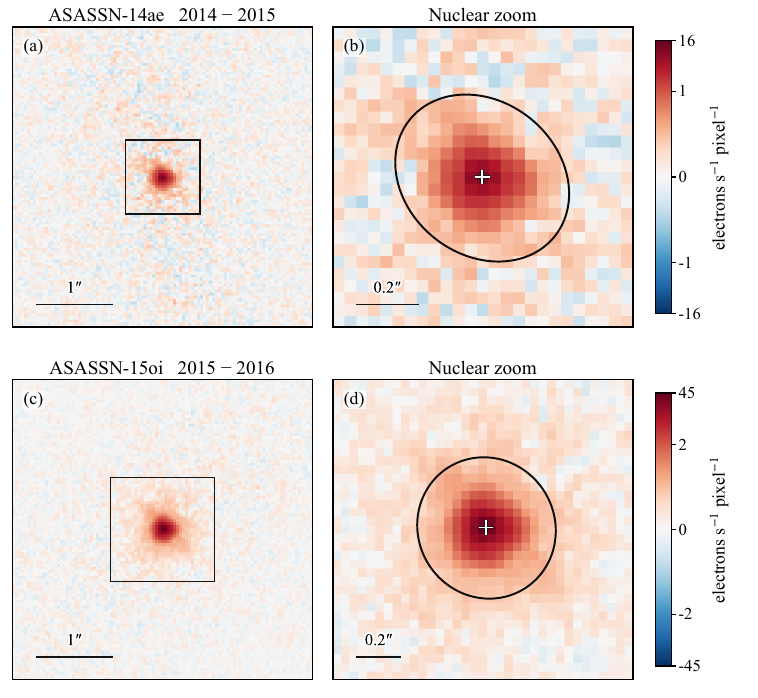}
\caption{F606W difference images of ASASSN-14ae (top) and ASASSN-15oi (bottom). Panel (a) shows the convolved 2014 image minus the 2015 image for ASASSN-14ae. Panel (c) shows the registered 2015 image minus the convolved 2016 template for ASASSN-15oi. The squares outline the nuclear regions enlarged in (b) and (d). Both panels in each row share the same color scale in electrons s$^{-1}$ pixel$^{-1}$. Red denotes positive residuals, including light from the nucleus that faded between visits, and blue denotes negative residuals. In each enlargement, the black ellipse marks the SExtractor Kron aperture used for photometry and the white cross marks the windowed centroid used for astrometry. The left panels cover $4.0'' \times 4.0''$. Scale bars span $1''$ at left and $0.2''$ at right.}\label{fig:difference}
\end{figure}

The fitted nuclear point source in ASASSN-14ae faded from \mbox{$23.22\pm0.12$} to \mbox{$10.13\pm0.12~\mu$Jy} between visits (Table~\ref{tab:flux}). The joint fit gives a decline of \mbox{$13.09\pm0.17~\mu$Jy}, and the compact residual in the difference image has a Kron-aperture flux density of \mbox{$13.47\pm0.09~\mu$Jy} (Figure~\ref{fig:difference}). In ASASSN-15oi the fitted point source faded from \mbox{$71.87\pm0.17$} to \mbox{$5.71\pm0.15~\mu$Jy}. The fitted decline is \mbox{$66.16\pm0.22~\mu$Jy}, compared with \mbox{$65.40\pm0.08~\mu$Jy} in the difference image. We estimated the formal uncertainties in the point-source magnitudes from the local curvature of the joint \(\chi^2\) surface near its minimum and propagated them to flux-density uncertainties. For the Kron measurements we propagated the difference-image pixel uncertainties within the measured aperture. For both sources, the Kron-aperture fluxes in the difference images agree with the jointly fitted declines to within 3\% (Table~\ref{tab:flux}).

\begin{table}[!b]
\centering
\setlength{\tabcolsep}{3.5pt}
\caption{Nuclear point-source F606W flux densities\label{tab:flux}}
\begin{tabular}{@{}lrr@{}}
\hline\hline
Measurement ($\mu$Jy) & ASASSN-14ae & ASASSN-15oi\\
\hline
Early point source & $23.22\pm0.12$& $71.87\pm0.17$\\
Late point source & $10.13\pm0.12$& $5.71\pm0.15$\\
Early minus late, fit & $13.09\pm0.17$& $66.16\pm0.22$\\
Difference, Kron aperture & $13.47\pm0.09$& $65.40\pm0.08$\\
\hline
\end{tabular}
\par\smallskip
{\footnotesize All uncertainties are formal $1\sigma$ errors. For the fitted flux decline, the two epoch-specific uncertainties were added in quadrature.\par}
\end{table}

\subsection{Offsets from the Host Centers}\label{error}

\begin{figure*}[!tbp]
\centering
\includegraphics[width=.87\linewidth]{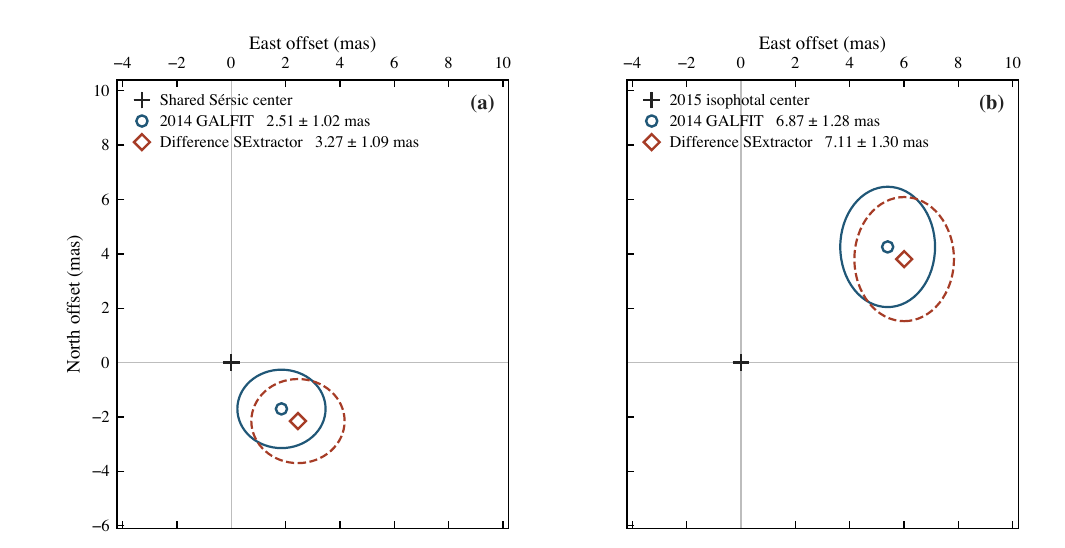}\par\smallskip
\includegraphics[width=.87\linewidth]{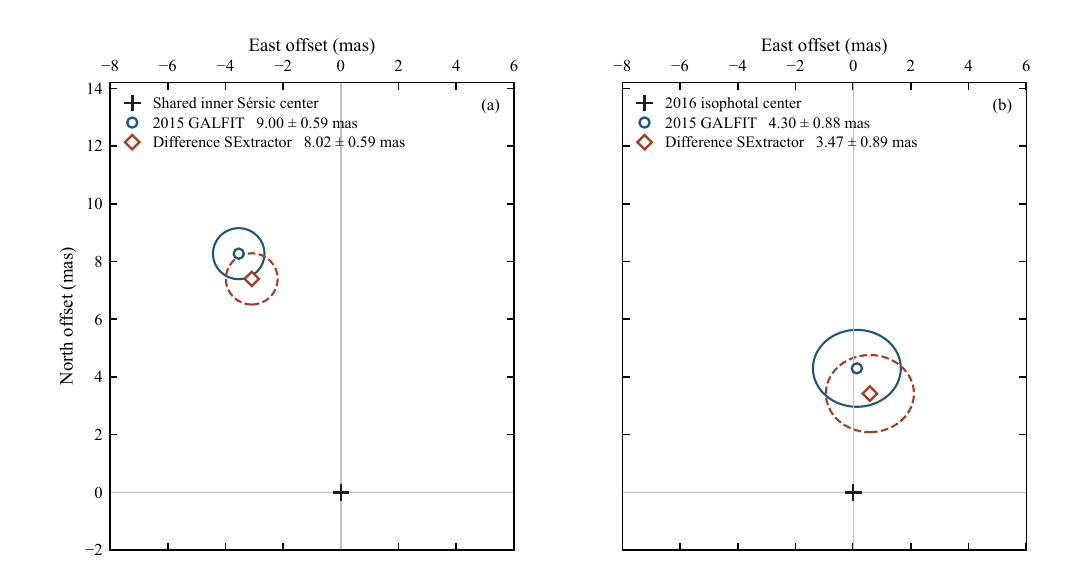}
\caption{Flare positions in ASASSN-14ae (upper row) and ASASSN-15oi (lower row). The cross at the origin marks the center of the shared inner S\'ersic component in the left column and the late-time masked isophotal center in the right column. East and north offsets are in mas, increasing to the right and upward. The open blue circle locates the early GALFIT point source, and the open red diamond locates the centroid of the fading light. The solid blue and dashed red ellipses enclose 68.27\% joint probability in the two coordinates for the respective measurements. Each legend reports the separation from the cross and its one-dimensional $1\sigma$ uncertainty projected along that displacement.}\label{fig:offsets}
\end{figure*}

For each TDE, we obtained two measurements of the flare position including the best-fit location of the early-epoch PSF point source from the joint GALFIT decomposition, and the windowed centroid of the fading emission in the difference image. The two flare positions agree closely, differing by only 0.75~mas for ASASSN-14ae and 0.98~mas for ASASSN-15oi. We first measured these positions relative to the center of the inner S\'ersic component from the joint GALFIT model, which shares a single center across both epochs (Figure~\ref{fig:offsets}). In ASASSN-14ae, where this component represents the compact bulge, both flare positions lie southeast of the bulge center, at $2.51\pm1.02$~mas ($2.16\pm0.87$~pc) for the early GALFIT point source and $3.27\pm1.09$~mas ($2.80\pm0.93$~pc) for the difference-image centroid. In ASASSN-15oi, both positions lie northwest of the inner S\'ersic center, at $9.00\pm0.59$~mas ($8.53\pm0.56$~pc) for the early point source and $8.02\pm0.59$~mas ($7.60\pm0.56$~pc) for the difference-image centroid.

We then used the surrounding stellar light in the late F606W image of each galaxy to define a second host center. To exclude the brightest core of the unresolved nuclear source, we masked a central circle of radius 3.5~pixels ($0.139$~arcsec), corresponding to $\approx 1.5$ times the late-epoch PSF FWHM in both hosts. Outside this mask, we fitted elliptical isophotes independently using Photutils \citep{Bradley2026Photutils} and applied uniform quality criteria to each ring, requiring fit convergence, at least 75\% valid azimuthal sampling, at least 14 valid sampled points, and a negative outward brightness gradient. For each galaxy, we selected the five innermost consecutive rings passing all criteria and took the median of their fitted centers in each coordinate as our preferred stellar center (Figure~\ref{fig:offsets}, right column). In ASASSN-14ae, all five rings spanning semimajor axes of 6--10~pixels ($0.24$--$0.40$~arcsec) passed. In ASASSN-15oi, the five innermost passing rings span 8--12~pixels ($0.32$--$0.48$~arcsec). Relative to this isophotal center, both flare positions in ASASSN-14ae lie to the northeast, at $6.87\pm1.28$~mas ($5.90\pm1.10$~pc) for the early GALFIT point source and $7.11\pm1.30$~mas ($6.11\pm1.12$~pc) for the difference-image centroid. In ASASSN-15oi, both positions lie almost due north of the isophotal center, at $4.30\pm0.88$~mas ($4.08\pm0.83$~pc) for the early point source and $3.47\pm0.89$~mas ($3.29\pm0.84$~pc) for the difference-image centroid.

\begin{table*}[!htbp]
\centering
\caption{Projected offsets of the nuclear sources\label{tab:offsets}}
\begin{tabular}{llcccc}
\hline\hline
& & \multicolumn{2}{c}{ASASSN-14ae} & \multicolumn{2}{c}{ASASSN-15oi}\\
Stellar reference & Transient position & Separation (mas) & Separation (pc) & Separation (mas) & Separation (pc)\\
\hline
Masked isophotes & Early GALFIT & $6.87\pm1.28$& $5.90\pm1.10$& $4.30\pm0.88$& $4.08\pm0.83$\\
                 & Difference & $7.11\pm1.30$& $6.11\pm1.12$& $3.47\pm0.89$& $3.29\pm0.84$\\
Inner S\'ersic   & Early GALFIT & $2.51\pm1.02$& $2.16\pm0.87$& $9.00\pm0.59$& $8.53\pm0.56$\\
                 & Difference & $3.27\pm1.09$& $2.80\pm0.93$& $8.02\pm0.59$& $7.60\pm0.56$\\
\hline
\end{tabular}
\par\smallskip
\begin{minipage}{.90\linewidth}\footnotesize
\textit{Note.} The errors are formal $1\sigma$ uncertainties projected along the measured offset. Both transient positions use the late-epoch astrometric frame. The inner S\'ersic center is fitted jointly to the two epochs.
\end{minipage}
\end{table*}

Table~\ref{tab:offsets} gives the formal $1\sigma$ uncertainty along each measured flare--host offset. It includes contributions from the flare position, the adopted host center, and the relative registration of the two visits. We estimated the positional uncertainties of the early point source and the shared inner S\'ersic component from the curvature of the joint fit at its minimum. For the difference-image centroid, we propagated the pixel uncertainties through the windowed-centroid measurement. For the masked isophotal center, we used the rms scatter of the five fitted ring centers about their median position along each sky axis, which is 0.48~mas east and 1.13~mas north (1.23~mas in two dimensions) for ASASSN-14ae and 0.85~mas east and 0.69~mas north (1.10~mas in two dimensions) for ASASSN-15oi. To estimate the registration uncertainty at the nucleus, we used a bootstrap method. Specifically, we resampled the reference candidates with replacement and refitted the translation and rotation with outlier rejection in each of 5,000 trials. The resulting east and north registration uncertainties are 1.04 and 0.91~mas for ASASSN-14ae and 0.53 and 0.54~mas for ASASSN-15oi. For each offset, we combined these three uncertainty contributions in quadrature independently along the east and north axes and projected the resulting error onto the direction of the measured displacement.

\section{Discussion}\label{sec:discussion}

\subsection{Residual Nuclear Light and the Definition of the Host Center}

In both galaxies, the joint fits reveal a persistent unresolved optical source in the late-epoch F606W images, with fitted flux densities of $10.13~\mu$Jy in ASASSN-14ae ($\approx 44\%$ of its early point-source flux) and $5.71~\mu$Jy in ASASSN-15oi ($\approx 8\%$; Table~\ref{tab:flux}). With only a single optical band, this late unresolved emission cannot be cleanly separated into residual TDE light versus compact nuclear starlight. The ultraviolet data illustrate this ambiguity. In ASASSN-14ae, the second \textit{HST} visit coincided with the late-time UVM2 plateau (Figure~\ref{fig:epochs}), consistent with the persistent late-time ultraviolet emission seen in other optically selected TDEs \citep{LateUV}, suggesting that residual flare light likely contributes significantly. By contrast, in ASASSN-15oi the ultraviolet emission continued to fade without a detected plateau, and \textit{Swift}/UVOT measured only a UVM2 upper limit 0.25~days after the second \textit{HST} visit even though the optical point source remained clearly detected, leaving the relative contributions of residual flare light and unresolved starlight uncertain.

In an earlier analysis of the ASASSN-14ae images, \citet{BrownThesis} pointed out that light remaining from the flare could pull the measured late-time nuclear peak toward the transient and reduce the apparent separation. This matters even when the variable source itself is well localized. Subtraction isolates the light that faded, but a measurement from the late nuclear peak still gives residual light a role in defining the origin. To reduce the influence of residual flare light on the measured host center, we masked the central nuclear region in each late-epoch image and defined our preferred center from the surrounding stellar isophotes (Section~\ref{error}).

The inferred offsets depend sensitively on the choice of host galaxy center. The inner S\'ersic component and the masked isophotes yield centers separated by 6.94~mas in ASASSN-14ae and 5.41~mas in ASASSN-15oi, considerably exceeding the $\sim1$~mas scatter among the individual isophotal centers. Adopting the inner S\'ersic center reduces the inferred offset for ASASSN-14ae but increases it for ASASSN-15oi (Figure~\ref{fig:offsets}).

These differences highlight the difficulty of determining the photometric center of a galaxy on parsec scales, particularly when residual TDE emission may still be present in the late-time images. In the joint decomposition, the unresolved nuclear source and the compact inner S\'ersic component both contribute to the light in the central pixels. Degeneracies between these components, together with PSF mismatch and unmodeled nuclear structure, can bias the fitted S\'ersic center. Intrinsic variations in the stellar light distribution may also contribute, since different stellar components need not be concentric and the photometric center can vary with radius. We favor the masked isophotal center because it traces the surrounding starlight at projected radii of several hundred parsecs, reducing the influence of residual nuclear emission without assuming a specific functional form for the radial surface brightness profile.

Despite these uncertainties, both methods of localizing the flares place ASASSN-14ae and ASASSN-15oi within a few projected parsecs of their host photometric centers, regardless of which stellar center is adopted. Whether either TDE is displaced from the dynamical center of its host galaxy remains uncertain.

\subsection{Comparison with Other TDE Localizations}

Using the same two \textit{HST} images of ASASSN-14ae, \citet{BrownThesis} measured an offset of $13.0 \pm 3.0$~mas from the fitted bulge center and $3.4 \pm 2.8$~mas from the late-time nuclear light peak. The bulge measurement provides the more direct comparison with our inner S\'ersic result: we find $3.27 \pm 1.09$~mas for the difference-image centroid, reducing the formal uncertainty by nearly a factor of three. Differences in the image registration, PSF construction, and host modeling may all contribute to the change in the measured separation. Relative to our preferred masked isophotal center, the difference-image offset is $7.11 \pm 1.30$~mas ($6.11 \pm 1.12$~pc), reducing the formal uncertainty by two orders of magnitude compared with the ground-based uncertainty of $\sim 120$~pc \citep{Holoien2014}.  For ASASSN-15oi, \citet{Holoien15oi} reported a ground-based offset of $90 \pm 60$~mas. Our \textit{HST} difference-image centroid lies $3.47 \pm 0.89$~mas from the masked isophotal center, reducing the formal uncertainty in projected separation from about 57~pc to 0.84~pc.

The uncertainty budget shows what makes parsec-scale localization possible in these two hosts. Projected along the measured offsets, the uncertainties in the difference-image centroids are only 0.40~mas for ASASSN-14ae and 0.09~mas for ASASSN-15oi. The larger contributions come from inter-epoch registration (1.00 and 0.54~mas, respectively) and from locating the isophotal centers (0.73 and 0.70~mas). Thus, once the fading source is well detected, the precision depends primarily on how accurately the two images can be registered and how consistently the surrounding stellar light defines a center. The formal radial uncertainties of about 1~pc apply to offsets measured from those isophotal centers. Whether either flare is displaced from the dynamical center remains an open question.

\section{Conclusions}\label{sec:conclusions}

We used two epochs of \textit{HST}/WFC3 F606W imaging to measure how close ASASSN-14ae and ASASSN-15oi lie to the photometric centers of their hosts. Both TDEs appeared nuclear in ground-based images and faded appreciably between the two \textit{HST} visits. For each event, we measured the flare position in two ways: we fitted the host and point source jointly across both epochs, and we measured the centroid of the fading emission in the difference image. For ASASSN-14ae, the joint fit and image subtraction give fading flux densities of $13.09\pm0.17$ and $13.47\pm0.09~\mu$Jy, respectively. For ASASSN-15oi, the difference image recovers about 99\% of the fitted decline. The flare positions from the two methods differ by 0.75~mas for ASASSN-14ae and 0.98~mas for ASASSN-15oi.

We measured each host's photometric center from the surrounding stellar isophotes after masking the nucleus to minimize the influence of residual flare light. For ASASSN-14ae, the joint fit and image subtraction give projected offsets of $5.9 \pm 1.1$ and $6.1 \pm 1.1$~pc, respectively, both to the northeast of this center. For ASASSN-15oi, the corresponding offsets are $4.1 \pm 0.8$ and $3.3 \pm 0.8$~pc, both nearly due north. For these adopted centers, the formal radial uncertainties are about 1~pc, compared with 120~pc for ASASSN-14ae and 57~pc for ASASSN-15oi from ground-based imaging. Adopting the center of the fitted inner S\'ersic component reduces the inferred offset to about 2--3~pc for ASASSN-14ae and increases it to about 8~pc for ASASSN-15oi. In both hosts, the inferred separation thus depends more on how the stellar center is defined than on how the flare is localized. Whether either TDE is displaced from its host's dynamical center remains uncertain.

Our study illustrates the power of high-resolution space-based imaging to pinpoint where a TDE occurred within its host galaxy. The launches of \textit{Euclid}~\citep{Euclid2025} and the \textit{Nancy Grace Roman Space Telescope}~\citep{Akeson2019}, together with the forthcoming Chinese Space Station Survey Telescope (CSST)~\citep{CSST2026} and its onboard Multi-Channel Imager~\citep{Zheng2026RAA}, mark the beginning of an era of wide-field, high-resolution space imaging across the near-ultraviolet, optical, and near-infrared. For TDEs discovered by time-domain surveys, these missions will increasingly provide reference images obtained before the flare. Their multiband coverage will also allow us to test how the inferred host center shifts with wavelength in galaxies with dust or complex central structure. Where high-resolution imaging also captures the flare, the relative astrometry demonstrated here can be applied directly to search for small offsets among events classified as nuclear from the ground. Our analysis of ASASSN-14ae and ASASSN-15oi serves as a pilot for such searches. Extending this approach to a well-defined sample will allow us to measure the distribution of projected TDE offsets and, in turn, constrain the population of massive black holes outside galactic nuclei.

\begin{acknowledgments}
We thank Kaiwen Li and Fujiang Yu for helpful discussions and their assistance with the sample selection and data reduction.
This work is supported by the National Natural Science Foundation of China (grants 12522303), the Strategic Priority Research Program of the Chinese Academy of Sciences (XDB0550200) and the China Manned Space Project (the CSST-MCI grant and grant no. CMS-CSST-2025-A18).
The authors appreciate the efforts of the teams of HST programs 13026 and 13853 for obtaining the observations of ASASSN-14ae and ASASSN-15oi, respectively, and thank the staff of the Mikulski Archive for Space Telescopes (MAST) for making these data publicly available.
\end{acknowledgments}
\facilities{HST(WFC3), Swift(UVOT), Gaia}
\software{Astropy \citep{Astropy2022}, DrizzlePac \citep{DrizzlePac}, SExtractor \citep{Bertin1996}, GALFIT \citep{Peng2002,Peng2010}, HOTPANTS \citep{Becker2015}, Photutils \citep{Bradley2026Photutils}}

\appendix
\section{Stellar PSFs and Astrometric Registration}\label{app:diagnostics}

\begin{figure}[!htbp]
\centering
\figurenum{A1}
\includegraphics[width=.6\linewidth]{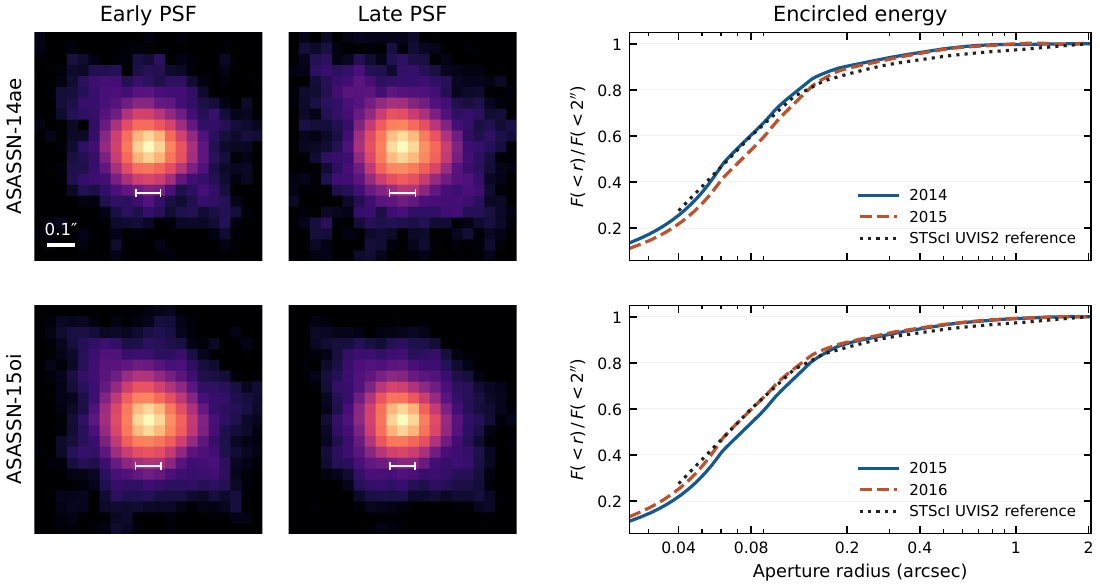}
\caption{Empirical F606W PSFs for ASASSN-14ae (top row) and ASASSN-15oi (bottom row). The left and middle columns show the central $21\times21$ pixels of the early- and late-epoch PSFs, respectively, each normalized to its peak and displayed on the same logarithmic stretch. The short capped white segment below each core indicates its circularized FWHM (89 and 95~mas for ASASSN-14ae; 94 and 90~mas for ASASSN-15oi), and the scale bar in the upper-left panel spans $0.1''$. The right panels compare the encircled-energy profiles of the early (solid blue) and late (dashed orange) empirical PSFs, normalized to the flux within $2''$, against the STScI WFC3/UVIS2 F606W calibration reference \citep[dotted black;][Table~4]{OConnor2026}. Differences at small radii may reflect variations in telescope focus, detector position, and the dither pattern.}\label{fig:psf}
\end{figure}

\begin{figure}[!htbp]
\centering
\figurenum{A2}
\includegraphics[width=.6\linewidth]{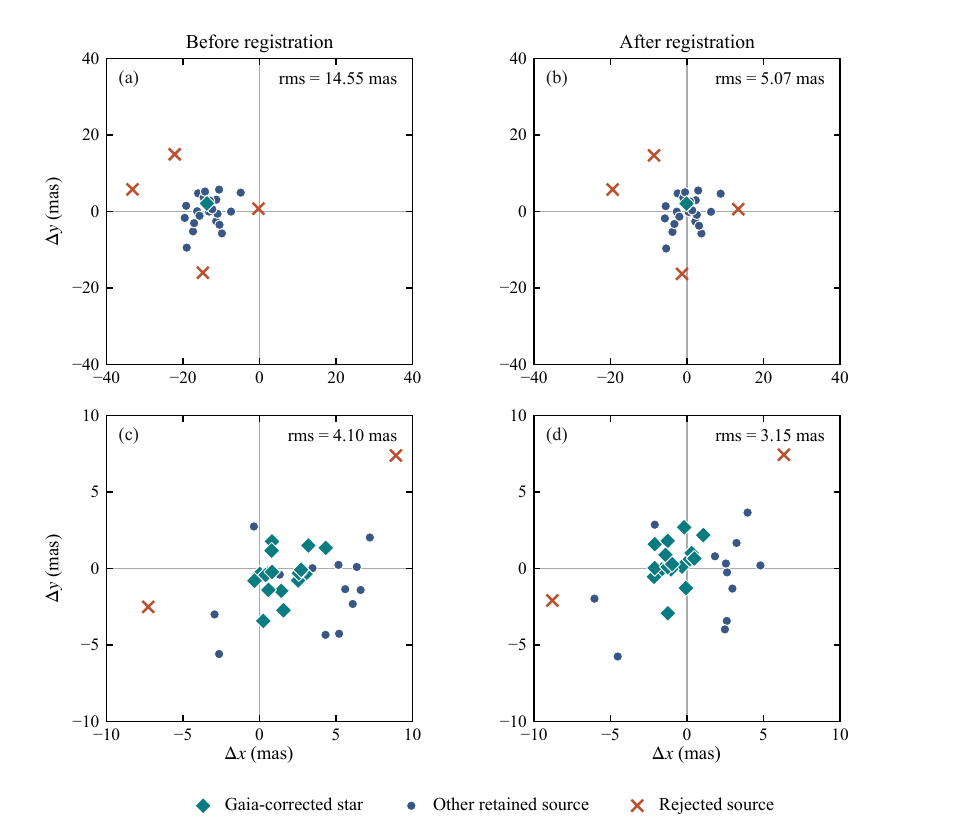}
\caption{Registration residuals for ASASSN-14ae (upper row) and ASASSN-15oi (lower row), before (left) and after (right) fitting two translations and a rotation. Each point gives the transformed early position minus the reference position along the late-image $x$ and $y$ axes, in mas. The lines intersect at zero residual. Filled diamonds mark retained stars corrected for Gaia proper motion and parallax, circles mark the other retained reference sources, and crosses mark rejected sources. Both columns show all candidates. The two-dimensional rms in each panel uses the same retained subset before and after registration, 25 of 29 sources for ASASSN-14ae and 30 of 32 for ASASSN-15oi. These values measure the scatter of field objects. The registration uncertainty at each nucleus is estimated separately by resampling the references.}\label{fig:registration}
\end{figure}

Figure~\ref{fig:psf} shows the empirical PSFs and their encircled-energy profiles constructed in Section~\ref{sec:reg}. Figure~\ref{fig:registration} compares the residuals of the field sources on the original and corrected coordinate systems. 

\clearpage

\bibliographystyle{aasjournalv7.1}

\bibliography{references}

\end{document}